\documentclass[aps,prab,reprint,superscriptaddress,floatfix,amsmath,amssymb,nofootinbib,longbibliography]{revtex4-2}
\usepackage{bm}
\usepackage{graphicx}
\usepackage{xcolor}
\usepackage{microtype}
\usepackage[hidelinks]{hyperref}
\hypersetup{pdfauthor={M. Otani},pdftitle={Alternating-phase focusing through phase slip in coupled-cavity linacs}}

\newif\ifshowchanges
\newcommand{\revisioncolor}{\ifshowchanges\color{red}\fi}
\begin{document}
% Working title.
\title{Alternating-phase focusing through phase slip in coupled-cavity linacs}
\author{M.~Otani}
\affiliation{High Energy Accelerator Research Organization (KEK), Tsukuba, Ibaraki, 305-0801, Japan}
\begin{abstract}
This study applies alternating-phase focusing to a coupled-cavity
linac with a constant cell length in each tank. The rf phase
seen by the beam changes as the particles gain energy.
By choosing the length and number of cells in each tank,
we used this phase slip to focus the beam longitudinally
and transversely without quadrupole magnets. We derived
the conditions for simultaneous stability and applied
them to a 1296-MHz disk-and-washer linac for positive
muons. Among four lattices, the smallest mean emittance
growth was obtained with two tanks per focusing period
and no prescribed ratio of the longitudinal to transverse
phase advances. Particle tracking simulations yielded a
transmission of $99.13\%$ from 4.30 to 39.53~MeV over
10.16~m, neglecting muon decay. The transverse and
longitudinal rms emittances increased by $9.9\%$ and
$13.2\%$, respectively.
\end{abstract}
\maketitle

\section{Introduction}
\label{sec:apf:intro}

Coupled-cavity linacs (CCLs) have been widely used for the acceleration of
charged particles in the intermediate- and high-velocity regimes owing to
their high effective shunt impedance and excellent field
stability~\cite{Wangler2008,Knapp1968,Bultman2001,Ao2012,Hotchi2021}. In
recent years, CCLs have also been developed for applications such as proton
therapy~\cite{Degiovanni2024} and muon acceleration~\cite{Otani2022}, where
compact accelerator configurations and high effective accelerating gradients
are particularly desirable. In conventional CCLs, a negative synchronous phase
is typically chosen to provide longitudinal focusing, while the associated
transverse defocusing is compensated for by magnetic quadrupoles placed
between accelerating tanks. Accommodating these quadrupoles requires
nonaccelerating sections, which reduce the overall accelerating gradient. In
addition, the use of bridge couplers to maintain rf coupling between adjacent
tanks increases the complexity of the accelerating
structure~\cite{Bultman2001}.

To simplify fabrication and reduce manufacturing costs, CCLs are often
designed with a constant cell length within each
tank~\cite{Bultman2001,Otani2022}. Consequently, as the particle velocity
increases during acceleration, the particles experience a phase slip relative
to the rf field. When the geometrical velocity of a tank lies between the
entrance and exit velocities of the reference particle, the direction of the
phase slip reverses within the tank, resulting in an approximately parabolic
phase distribution along the accelerating gaps. With an appropriate choice of
the entrance phase, the reference particle can thus traverse both positive and
negative rf phases within a single tank. This phase variation inherent in a
constant-cell-length CCL provides a natural mechanism for alternating-phase
focusing (APF).

The APF concept, originally proposed in the
1950s~\cite{Good1953,Fainberg1956}, enables simultaneous longitudinal and
transverse focusing by alternating the sign of the synchronous phase along an
accelerating structure. APF has been implemented in interdigital H-mode
drift-tube linacs (IH-DTLs), including injectors for heavy-ion cancer therapy
facilities~\cite{Iwata2006,Iwata2007} and a 324-MHz structure developed for a
muon linac~\cite{Otani2016,Nakazawa2026}. In conventional APF-DTLs, the
desired sequence of synchronous phases is realized by individually adjusting
the distances between successive accelerating gaps~\cite{Lauber2024}. APF
schemes employing independently phased superconducting resonators have also
been investigated~\cite{Dechoudhury2013}.
\mbox{Batygin}~\cite{Batygin2022} developed a Hamiltonian description of
phase slip in independently phased multicell cavities of fixed
cell length and applied it to the 805-MHz CCL at the Los Alamos
Neutron Science Center. Senichev \textit{et al.} analyzed
longitudinal stability in superconducting linacs with
constant-geometry cavities~\cite{Senichev2003} and derived a
criterion for transverse focusing by phase slip without
external quadrupoles~\cite{Senichev2005}.
The remaining design problem for a multitank CCL is to
maintain stability in both planes when the rf phases of
successive gaps in a tank cannot be set independently.
The choice of phase advances must also account for emittance
growth from rf nonlinearity, synchrobetatron coupling, and
beam mismatch during acceleration.

In this paper, we propose a systematic design method
for an APF-CCL that exploits the phase slip arising from
the constant cell length within each tank.
Section~\ref{sec:apf:theory}
derives the conditions for simultaneous longitudinal and
transverse stability and shows how to select the phase
advances. In Sec.~\ref{sec:apf:muon}, we apply this method
to a 1296-MHz disk-and-washer (DAW) CCL for accelerating
positive muons from approximately 4 to 40~MeV and compare
four lattices by multiparticle tracking. Section~IV
summarizes the results.

\section{Alternating-phase focusing in coupled-cavity linacs}
\label{sec:apf:theory}

\subsection{Phase slip in a tank with a constant cell length}
\label{sec:apf:slip}

We consider a particle of charge $e>0$ and rest mass $m$
in an axisymmetric accelerating field. The rf wavelength is
$\lambda$, $k=2\pi/\lambda$, and $s$ is the distance along the
axis. We write $p=\beta\gamma$ for the reference momentum in
units of $mc$. The phase $\phi_s$ refers to the arrival of the
reference particle, with zero phase at the accelerating crest
and positive phase for a later arrival. The reference phase varies
along the linac.

In a tank with geometrical velocity $\beta_g c$, the spacing
of successive accelerating gaps is $\ell=\beta_g\lambda/2$.
Accounting for the reversal of the field between gaps, we
obtain
\begin{equation}
 \phi_{s,j+1}-\phi_{s,j}
 = k\int_{s_j}^{s_{j+1}}\frac{ds}{\beta(s)}-\pi .
 \label{eq:apf:slip}
\end{equation}
The phase increases when $\beta<\beta_g$ and decreases when
$\beta>\beta_g$. A particle that crosses the geometrical
velocity within a tank therefore encounters a maximum in
$\phi_s$.

Let $G$ denote the effective accelerating gradient, including
the transit-time factor but excluding the phase factor. In a
cell-averaged description, the kinetic energy $W$ and the
reference phase obey
\begin{align}
 \frac{dW}{ds}&=eG\cos\phi_s, &
 \frac{d\phi_s}{ds}&=k\left(\frac{1}{\beta}
                     -\frac{1}{\beta_g}\right).
 \label{eq:apf:ref}
\end{align}
Using $d(1/\beta)/d\gamma=-1/p^3$ gives
\begin{equation}
 \frac{d^2\phi_s}{ds^2}
 =-\frac{keG}{mc^2p^3}\cos\phi_s .
 \label{eq:apf:curv}
\end{equation}

For an initial estimate, consider a tank of length
$L_t=n\ell$ with the phase maximum $P$ at its midpoint.
Approximating the curvature by its value there gives
\begin{align}
 \phi_s(v)&\simeq P-A(2v-1)^2,\quad v=s/L_t ,
 \label{eq:apf:parabola}\\
 A&\simeq \frac{\pi eG\lambda n^2}
 {16mc^2\beta_g\gamma_g^3}\cos P ,
 \label{eq:apf:A}
\end{align}
where $s$ is measured from the tank entrance,
$\gamma_g=(1-\beta_g^2)^{-1/2}$, and $A$ is the phase
excursion from either end to the maximum. As discussed
in Sec.~\ref{sec:apf:intro}, phase slip can naturally enable
APF when $0<P<A$, since the phase is negative at both ends
of the tank and positive at its midpoint.

\subsection{Simultaneous longitudinal and transverse stability}
\label{sec:apf:stability}

We analyze local stability by repeating the reference phase
profile of a single APF period. In the frozen approximation,
we hold $p$ and $G$ fixed in the linearized equations and
retain the phase slip due to acceleration. With $L$ denoting
the period length, we set $u=s/L$ and define
\begin{equation}
 f(u)=\sin\phi_s(u),\qquad
 Q=\frac{keGL^2}{2mc^2p^3}.
 \label{eq:apf:q}
\end{equation}
To first order in the gap
strength, the cell-averaged equations of motion are
\begin{equation}
 x''+Qf(u)x=0,\qquad
 \delta\phi''-2Qf(u)\delta\phi=0 ,
 \label{eq:apf:hill}
\end{equation}
where primes denote $d/du$ and $\delta\phi$ is the phase
deviation from $\phi_s$. The same transverse equation holds
for $y$. We use the subscript $z$ for the longitudinal plane.
See Appendix~\ref{app:apf:smooth} for the derivation of
Eq.~(\ref{eq:apf:hill}).

Let $X$ and $\Phi$ denote the slowly varying parts of $x$
and $\delta\phi$, respectively. To average Eq.~(\ref{eq:apf:hill}),
we separate $f$ into its mean $\bar f=\int_0^1 f(u)\,du$
and its oscillating part $f-\bar f$. Integrating the
oscillating part gives a periodic function $F(u)$, which we
choose to have zero mean. Its mean square $C$ enters the
averaged equations at second order in $Q$.
\begin{gather}
 F'=f-\bar f,\quad
 \int_0^1 F\,du=0,\quad C=\int_0^1 F^2\,du ,
 \label{eq:apf:C}\\[2pt]
 \begin{aligned}
 X''+(Q\bar f+Q^2C)X&=0,\\
 \Phi''+(-2Q\bar f+4Q^2C)\Phi&=0 .
 \end{aligned}
 \label{eq:apf:smooth}
\end{gather}
Appendix~\ref{app:apf:average} derives Eq.~(\ref{eq:apf:smooth})
for a fixed phase profile. The first-order terms have opposite
signs and vanish when $\bar f=0$.
To see why focusing remains, consider two weak thin lenses
of equal and opposite strength separated by a drift. For a
particle initially moving parallel to the axis, a focusing
kick reduces the offset at the next lens, whereas a defocusing
kick increases it. Since each kick is proportional to the
local offset, the focusing kick is stronger in either order.
In Eq.~(\ref{eq:apf:hill}), the $O(Q)$ change in displacement
gives an $O(Q^2)$ contribution to the force. For nonconstant
$f$, $C>0$ and this contribution is focusing in both planes.
The longitudinal term is four times the transverse term
because the factor of $-2$ in Eq.~(\ref{eq:apf:hill}) enters
twice.

For a period of $N$ discrete gaps, $\bar f$ is the
voltage-weighted mean of $\sin\varphi_i$, where $\varphi_i$
is the rf phase extrapolated from the cell entrance to the
center of gap $i$ at the entrance velocity
[Eq.~(\ref{eq:apf:extrapolated})]. We replace $C$ by $C_N$,
which depends on the gap positions, voltages, and phases.
Changes in energy, phase, and transverse
position during each gap crossing give additional
second-order corrections $\Delta_x$ and $\Delta_z$.
For a common frozen momentum $p$ and total effective
crest voltage $GL$, the averaged equations become
\begin{equation}
 \begin{gathered}
 X''+K_x X=0,\qquad \Phi''+K_z\Phi=0,\\
 \begin{aligned}
 K_x&=Q\bar f+Q^2C_N+\Delta_x,\\
 K_z&=-2Q\bar f+4Q^2C_N+\Delta_z .
 \end{aligned}
 \end{gathered}
 \label{eq:apf:discrete}
\end{equation}
Appendices~\ref{app:apf:gap} and~\ref{app:apf:product}
derive these coefficients from the single-gap and
one-period transfer matrices.
% Representative scales: signed medians over six APF periods each
% in V3, YV, YV2, X14b, YX, and Y1, excluding the matching section.
% Frozen momentum at the mean of the entrance and exit energies.
% Gaussian axial fields (rms width 0.08 cell lengths), 4.54 MV/m.
% Medians to six significant figures, in the order of the terms in Eq. (10):
% x: 0.493230, 0.495064, 0.0394601.  z: -0.986461, 1.98026, 0.00294219.
In the muon linac described in Sec.~\ref{sec:apf:muon}, the first- and
second-order focusing terms are typically comparable in
magnitude, while the finite-gap correction is smaller by
roughly one order of magnitude in the transverse plane and
three orders of magnitude in the longitudinal plane.

For positive $K_x$ and $K_z$, the phase advances per APF
period are
\[
 \mu_x\simeq\sqrt{K_x},\qquad \mu_z\simeq\sqrt{K_z}.
\]
For $Q>0$, the conditions $K_x>0$ and $K_z>0$ give the
following interval of simultaneous stability in the
averaged model,
\begin{equation}
 \boxed{-QC_N-\frac{\Delta_x}{Q}
  < \bar f <
  2QC_N+\frac{\Delta_z}{2Q}.}
 \label{eq:apf:window}
\end{equation}
Equation~(\ref{eq:apf:window}) estimates the stability
boundaries at which either the transverse or longitudinal
phase advance vanishes. For a more accurate stability
analysis, we evaluate the transfer matrix over one APF
period.

\subsection{Design guidelines for APF-CCLs}
\label{sec:apf:design}

\subsubsection{Choice of the mean focusing strength}

Summing the squared phase advances over the two transverse
planes and the longitudinal plane cancels the first-order
terms in Eq.~(\ref{eq:apf:discrete}) and gives
\begin{equation}
 2\mu_x^2+\mu_z^2\simeq 6Q^2 C_N+2\Delta_x+\Delta_z .
 \label{eq:apf:budget}
\end{equation}
For a given entrance energy and accelerating gradient,
the cell count $n$, geometrical velocity $\beta_g c$,
and entrance phase $\phi_{\rm in}$ of each tank determine
the phase profile. We choose these parameters so that
$\bar f$ lies within the stability interval in
Eq.~(\ref{eq:apf:window}).
At fixed $Q$, $C_N$, and $\Delta_{x,z}$,
increasing $\bar f$ raises $\mu_x^2$ and lowers $\mu_z^2$
by twice as much.

One choice for an initial lattice is to set $\bar f=0$.
The first-order forces then cancel over a period. For
$C_N>0$ and negligible finite-gap corrections,
Eq.~(\ref{eq:apf:discrete}) gives $\mu_z\simeq2\mu_x$.
At $\mu_z=2\mu_x$, however, longitudinal
and transverse oscillations can couple through a difference
resonance and increase the projected emittance in one
plane~\cite{Cheng1993}.

A second choice is to set $\mu_x=\mu_z$. With the sum in
Eq.~(\ref{eq:apf:budget}) fixed, any departure from equality
reduces the phase advance in one plane below the common
value. Equalizing the phase advances therefore maximizes
the smaller of the two. From Eq.~(\ref{eq:apf:discrete}),
the required mean is
\begin{equation}
 \bar f_{\rm eq}=QC_N+
 \frac{\Delta_z-\Delta_x}{3Q}.
 \label{eq:apf:balance}
\end{equation}
In a CCL, changing the entrance phase generally changes
$C_N$ and $\Delta_{x,z}$ as well. We therefore use
Eq.~(\ref{eq:apf:balance}) as a guide when selecting a
realizable phase profile.

\begin{figure}[tb]
\centering
\includegraphics[width=\columnwidth]{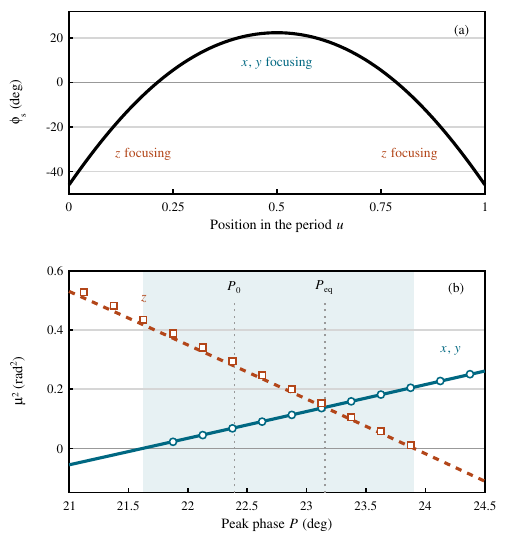}
\caption{\label{fig:apf:example}Symmetric one-tank model at $Q=5$.
(a) Reference phase at zero mean RF focusing ($P_0$).
(b) Squared phase advances inferred from Eq.~(\ref{eq:apf:smooth}) (lines)
and direct integration of Eq.~(\ref{eq:apf:hill}) (symbols, real phase advances only).
Shading marks the interval in which both second-order expressions are positive.
The two lines cross at $P_{\rm eq}$.}
\end{figure}

Figure~\ref{fig:apf:example} illustrates the two choices in
the smooth model. For a symmetric period with $Q=5$ we
integrate $\phi_s''=-2Q\cos\phi_s$ from the midpoint with
$\phi_s(1/2)=P$ and $\phi_s'(1/2)=0$. We retain the full
sine of the resulting phase in Eq.~(\ref{eq:apf:C}).
Zero mean focusing occurs at $P_0=22.39^\circ$, whereas
the second-order phase advances are equal at
$P_{\rm eq}=23.15^\circ$. The predicted interval of
simultaneous stability is $21.62^\circ<P<23.90^\circ$.
Direct integration of the two Hill equations gives
$21.63^\circ<P<23.93^\circ$ for the same band.
This example tests the smooth approximation in isolation from the accelerating lattice in Sec.~\ref{sec:apf:muon}.

\subsubsection{Phase advances in an accelerating lattice}

The frozen approximation in Sec.~\ref{sec:apf:stability}
holds $p$ fixed in the linearized equations, but $p$ can
change appreciably within one APF period at the low-energy
end of the muon linac. We therefore construct the
one-period transfer matrix $R_j$ in each plane ($j=x,z$)
by multiplying the linear transfer matrices of the gaps
and intervening drifts along the accelerating reference
trajectory.
In the coordinates of Appendix~\ref{app:apf:gap}, we define
\begin{equation}
 T_j=\frac{\operatorname{Tr} R_j}{2\sqrt{\det R_j}},
 \qquad \cos\mu_j=T_j .
 \label{eq:apf:trace}
\end{equation}
The determinant is unity for the ideal linear maps.
Local linear stability requires $|T_j|<1$ if the same map
is repeated. We determine the branch of $\mu_j$ by following
the phase through the period. Since successive periods of
an accelerating lattice are different, this local test alone
does not determine the envelope along the linac.

For the low beam current considered here, the conventional
$90^\circ$ limit used in the muon DAW design~\cite{Otani2019DAW}
is a conservative choice. In high-current proton linacs,
keeping the zero-current transverse phase advance below
$90^\circ$ per period helps avoid the stop band associated
with a fourth-order space-charge resonance and an envelope
instability~\cite{Wangler2008,Hofmann2015}.
In Sec.~\ref{sec:apf:muon}, the same limit is applied to
both planes,
\begin{equation}
 0<\mu_j<\pi/2\qquad (j=x,z).
 \label{eq:apf:cap}
\end{equation}

\subsubsection{Choice of cell number and geometrical velocity}
\label{sec:apf:geometry}

For a target phase excursion $A$, Eq.~(\ref{eq:apf:A}) provides
a starting value for the cell number,
\begin{equation}
 n \simeq
 \left(\frac{16mc^2\beta_g\gamma_g^3 A}
 {\pi eG\lambda\cos P}\right)^{1/2}.
 \label{eq:apf:n}
\end{equation}
For a prescribed phase change $\Delta\phi_s$ from the
entrance to the exit of a tank, integration of
Eq.~(\ref{eq:apf:ref}) gives
\begin{equation}
 \frac{1}{\beta_g}=\frac{1}{L_t}
 \left[\int_0^{L_t}\frac{ds}{\beta(s)}
              -\frac{\Delta\phi_s}{k}\right].
 \label{eq:apf:bg}
\end{equation}
For each trial $n$ we adjust $\beta_g$ iteratively to
obtain the desired exit phase, since the tank length
$L_t=n\beta_g\lambda/2$ also depends on $\beta_g$.

In a symmetric one-tank period, the phase must rise and
fall within the same tank. This limits the phase excursion
for small $n$ [Eq.~(\ref{eq:apf:A})]. With two tanks, we
can choose $\beta_{g,1}>\beta_b>\beta_{g,2}$, where
$\beta_b c$ is the particle velocity at the junction.
The phase then rises throughout the first tank and falls
throughout the second [Eq.~(\ref{eq:apf:ref})]. Adjusting
the two geometrical velocities separately allows a larger
phase excursion, which can increase $C_N$ and strengthen
second-order focusing even at fixed $Q$
[Eq.~(\ref{eq:apf:discrete})].

\section{Design of a muon linac}
\label{sec:apf:muon}

\subsection{Lattice design and tracking}

We applied the design procedure of Sec.~\ref{sec:apf:design}
to the intermediate-velocity DAW section of the J-PARC
muon linac. 
The reference structure operates at 1296~MHz
and houses quadrupole doublets in the bridge couplers
between tanks~\cite{Kondo2025DAW}. 
%{\revisioncolor A tank denotes a section of
%constant cell length. 
%Given the strong DAW coupling,
%we model the 14 tanks in case D as one continuous
%176-cell cavity without bridge couplers and assume
%a single rf source feeding it at one end.
%} 
In the APF model, the
tanks follow one another without additional drifts or
external focusing. 
With an effective accelerating gradient
$G=4.54~{\rm MV/m}$, the kinetic energy of the reference
muon increases from 4.3 to 39.5~MeV. 
For the beam from the upstream
IH-DTL~\cite{Otani2022,Nakazawa2026}, we assumed a normalized
rms emittance of $0.30\pi~{\rm mm\,mrad}$ in each transverse
plane and an rms emittance of $0.080\pi~{\rm deg\,MeV}$
in $(\delta\phi,\delta W)$, with phase measured at 1296~MHz.

\begin{figure*}[!t]
\centering
\includegraphics[width=\textwidth]{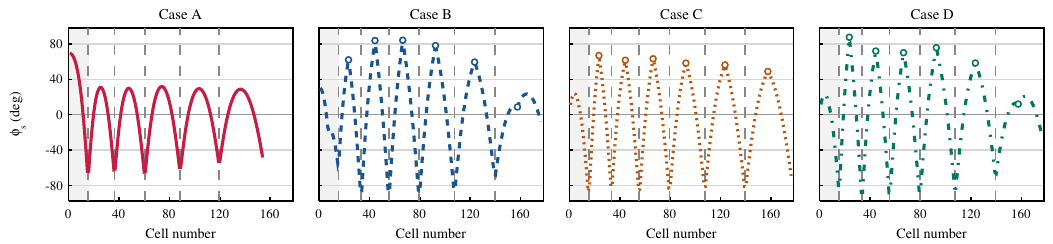}
\caption{\label{fig:daw:lattice}Synchronous phase at the
gap centers (lines). Open circles mark
the phase at the junction of the two tanks within each
period in cases B--D. The shaded region includes tanks
1 and 2. Vertical dashed lines mark the start of each
APF period.}
\end{figure*}

We compared four lattices summarized in
Table~\ref{tab:daw}. In each lattice, the first two
tanks (7 and 8 cells) form a nonperiodic entrance
section for beam matching. Downstream of this section,
we adopted the two configurations discussed in
Sec.~\ref{sec:apf:geometry}, with one tank per APF
period in case A and two tanks in cases B--D.
The cell counts of the remaining tanks are
$(21,24,28,31,35)$ in A and
$(8,10,11,11,11,13,13,15,16,16,18,19)$ in B--D.
As shown in Fig.~\ref{fig:daw:lattice}, the synchronous
phase peaks within each APF tank in A and at the
junction of the two tanks in the first five periods
of B--D. In the last period, the junction is a
maximum in C and a local minimum in B and D.
We imposed $\mu_z=\mu_x$ in B and $\mu_z=2\mu_x$ in C,
while leaving the ratio $\mu_z/\mu_x$ free in A and D.
Each APF period was required to satisfy the stability
and phase advance criteria of Eqs.~(\ref{eq:apf:trace})
and (\ref{eq:apf:cap}). The same $90^\circ$ limit
was applied to the phase advance $\Delta\mu_{{\rm Tw},j}$
obtained by propagating the entrance Twiss parameters
(Appendix~\ref{app:apf:product}).
Table~\ref{tab:daw:periods} lists the local phase
advances for each APF period.
The optimization variables were the injection phase,
the entrance Twiss parameters, and the exit phase of
each tank, with $\beta_g$ determined from
Eq.~(\ref{eq:apf:bg}).
In A, the number of periods and the cell count per
tank were also varied to maximize transmission.
In B--D, the objective was to minimize the mean of
the transverse and longitudinal rms emittance growth
rates with a transmission target of at least $99\%$.

%We calculated the transfer matrices along the accelerating
%orbit. We also propagated the entrance Twiss parameters to
%compute the phase advance $\Delta\mu_{{\rm Tw},j}$ over
%each APF period (Appendix~\ref{app:apf:product}).
%For a beam matched to the local periodic lattice,
%$\Delta\mu_{{\rm Tw},j}$ coincides with $\mu_j$, but the
%two generally differ in an accelerating linac.
%At the nominal rf settings, we imposed
%$|T_j|<1$ [Eq.~(\ref{eq:apf:trace})], the phase advance
%limit in Eq.~(\ref{eq:apf:cap}), and
%$0<\Delta\mu_{{\rm Tw},j}<\pi/2$ on each APF period,
%excluding the two entrance tanks.

%We jointly optimized the injection phase, the
%entrance Twiss parameters, and the exit phases of
%all tanks. For each trial exit phase
%we solved for the corresponding $\beta_g$ using
%Eq.~(\ref{eq:apf:bg}). We screened candidates
%using nonlinear longitudinal transport and linear transverse
%maps about the individual longitudinal trajectories.
%For case A, we varied the number of periods
%and the cell count of each tank and selected the refined
%candidate with the highest predicted transmission.
%For cases B--D, we sought to minimize the mean of the
%transverse and longitudinal rms emittance growth rates
%with a transmission target of at least $99\%$.

\begin{table}[t]
\caption{\label{tab:daw}Lattice parameters,
entrance conditions, and nominal GPT results. The phase
$\phi_s(0)$ is defined at the entrance to the first cell.
The transverse rms size $\sigma_\perp$ is the mean of
$\sigma_x$ and $\sigma_y$.
{\revisioncolor At injection, axial symmetry gives
$\beta_y=\beta_x$ and $\alpha_y=\alpha_x$.
We define $\alpha_z=-\langle\delta\phi\,\delta W\rangle/\epsilon_z$,
with $\delta\phi>0$ for late arrivals.}}
\centering
\setlength{\tabcolsep}{2.2pt}
\begin{ruledtabular}
\begin{tabular}{@{}lrrrr@{}}
Quantity & A & B & C & D\\
\hline
Tanks & 7 & 14 & 14 & 14\\
APF periods & 5 & 6 & 6 & 6\\
Cells & 154 & 176 & 176 & 176\\
Length (m) & 8.901 & 10.219 & 10.311 & 10.156\\
$\phi_s(0)$ (deg) & 69.06 & 29.49 & 6.36 & 6.86\\
$\beta_x$ (m) & 0.350 & 1.814 & 1.859 & 1.323\\
$\alpha_x$ & $-1.977$ & 0.350 & $-0.307$ & $-0.005$\\
$\sigma_\phi$ (deg) & 7.44 & 3.11 & 5.72 & 4.58\\
$\sigma_W$ (keV) & 76.7 & 35.8 & 61.8 & 50.8\\
{\revisioncolor$\alpha_z$} & {\revisioncolor$-7.068$} & {\revisioncolor$-0.969$} & {\revisioncolor$-4.301$} & {\revisioncolor$-2.729$}\\
\hline
$\max\sigma_\perp$ (mm) & 2.29 & 1.47 & 2.15 & 1.68\\
$\mathcal T$ (\%) & 95.62 & 95.11 & 99.70 & 99.13\\
$g_\perp$ (\%) & 246.3 & 29.2 & 140.4 & 9.9\\
$g_z$ (\%) & 142.6 & 108.6 & 5.4 & 13.2\\
\end{tabular}
\end{ruledtabular}
\end{table}

\begin{table}[!t]
\caption{\label{tab:daw:periods}Local phase advances
$(\mu_x,\mu_z)$ in degrees from small-displacement tracking
in GPT. Each APF period comprises one tank
in A and two tanks in B--D.}
\centering
\setlength{\tabcolsep}{2.2pt}
\begin{ruledtabular}
\begin{tabular}{@{}crrrr@{}}
Period & A & B & C & D\\
\hline
1 & $(24.6,89.6)$ & $(48.6,48.6)$ & $(38.1,76.3)$ & $(60.4,47.2)$\\
2 & $(17.6,88.0)$ & $(66.7,66.7)$ & $(44.9,89.8)$ & $(56.0,89.4)$\\
3 & $(33.5,74.7)$ & $(65.4,65.4)$ & $(42.7,85.3)$ & $(50.9,87.8)$\\
4 & $(29.4,57.8)$ & $(70.1,70.1)$ & $(44.1,88.2)$ & $(69.1,72.0)$\\
5 & $(34.9,34.2)$ & $(61.6,61.6)$ & $(42.9,85.8)$ & $(62.0,58.8)$\\
6 & --- & $(24.0,24.0)$ & $(39.2,78.3)$ & $(6.3,46.7)$\\
\end{tabular}
\end{ruledtabular}
\end{table}

The four selected lattices were then evaluated with
General Particle Tracer (GPT)~\cite{deLoos1996},
using the same 65\,536 weighted samples of a
six-dimensional Gaussian distribution in normalized
coordinates. 
Based on the simulated DAW field profile
(Fig.~8 of Ref.~\cite{Takeuchi2021DAW}), we modeled
the on-axis field as a Gaussian of rms width $0.08\ell$
centered at each gap, with alternating signs and an
effective gap voltage of $G\ell$ at $\beta_g$.
The GPT element \texttt{map1D\_TM} interpolates the
on-axis field using a cubic spline and computes
$E_r$ and $B_\theta$ to first order in $r$
[Eq.~(\ref{eq:apf:nearaxis})].
Space charge and muon decay were neglected.
The transmission $\mathcal T$ is the weighted fraction
of particles remaining within the 12-mm aperture
radius and within $\pm60^\circ$ of the reference
phase at every gap center and cell exit.
The rms emittance growth is defined as
$g=\epsilon_{\rm out}/\epsilon_{\rm in}-1$,
using the full input bunch and the transmitted
particles at the exit, with
$\epsilon_{n,\perp}=(\epsilon_{n,x}+\epsilon_{n,y})/2$.
%To represent the localized
%peaks in the simulated on-axis DAW field (Fig.~8 of
%Ref.~\cite{Takeuchi2021DAW}), we centered a Gaussian of
%rms width $0.08\ell$ in each gap. We reversed the field
%sign between adjacent cells and normalized the amplitude
%to give an effective gap voltage $G\ell$ at $\beta_g$.
%{\revisioncolor The GPT element \texttt{map1D\_TM} interpolates
%the on-axis field $E_z$ with a cubic spline. Its spatial
%and temporal derivatives give $E_r$ and $B_\theta$,
%respectively, to first order in $r$ [Eq.~(\ref{eq:apf:nearaxis})].}
%We neglected space charge and muon decay.
%We counted a particle as transmitted if it stayed within
%the 12-mm aperture radius and within $\pm60^\circ$ of
%the reference phase at every gap center and cell exit.
%We denote the transmitted weight fraction by $\mathcal T$
%and the mean of the two normalized transverse emittances
%by $\epsilon_{n,\perp}$. We define the fractional growth
%$g=\epsilon_{\rm out}/\epsilon_{\rm in}-1$ using the
%transmitted particles at the exit and the full bunch at
%the entrance. In tests with 2048 particles per case,
%halving the maximum time step left $\mathcal T$, $g_\perp$,
%and $g_z$ unchanged at the precision of Table~\ref{tab:daw}.

\begin{figure*}[!t]
\centering
\includegraphics[width=\textwidth]{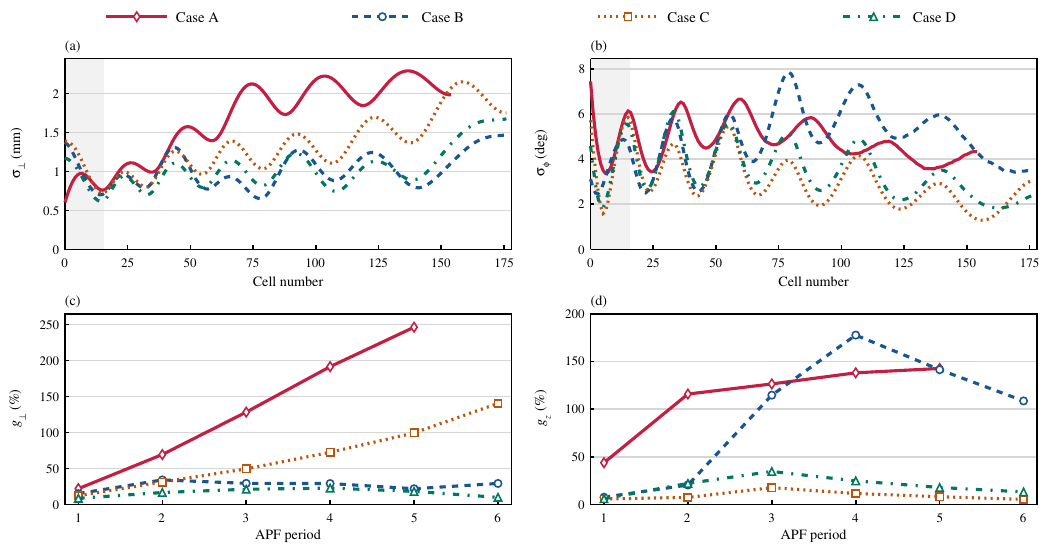}
\caption{\label{fig:daw:beam}Multiparticle GPT results for the four lattices.
Panels (a) and (b) show the transverse rms size and rms
bunch phase width at injection and at each cell exit.
Panels (c) and (d) show the transverse and longitudinal
rms emittance growth relative to injection at each APF
period exit. Each point includes particles that satisfied
both transmission cuts up to that position. Case A ends
at cell 154 (period 5) and cases B--D at cell 176 (period 6).}
\end{figure*}

\subsection{Beam dynamics and sensitivity to rf errors}

%Table~\ref{tab:daw} summarizes the four lattices and their
%entrance beam parameters. The cell counts per tank are
%$(7,8,21,24,28,31,35)$ in A and
%$(7,8,8,10,11,11,11,13,13,15,16,16,18,19)$ in B--D.
%The phase peaks inside each of the five APF tanks in A
%(Fig.~\ref{fig:daw:lattice}). In B--D it peaks at the
%junction of the two tanks in periods 1--5. In period 6
%the junction remains a maximum in C and becomes a local
%minimum in B and D. Table~\ref{tab:daw:periods} lists the
%local phase advances. In the last period of D, for example,
%$\mu_x=6.3^\circ$, whereas the injected beam accumulates
%$\Delta\mu_{{\rm Tw},x}=39.1^\circ$.

Figure~\ref{fig:daw:beam} shows the transverse beam size,
bunch phase width, and emittance growth along the linac.
Cases C and D met the $99\%$ transmission target.
Case D gave the smallest mean emittance growth of the
four lattices, $11.6\%$ ($g_\perp=9.9\%$, $g_z=13.2\%$),
at a transmission of $99.13\%$.

The one-tank periods in A illustrate the constraint
discussed in Sec.~\ref{sec:apf:geometry}. In periods 1--5,
the phase excursion was smaller in A than in D
(Fig.~\ref{fig:daw:lattice}), and $C_N$ in A was roughly
half its value in D ($40$--$47\%$). This smaller $C_N$
was the main reason for the weaker second-order focusing
in A. Even in the first three periods, where $Q$ was
larger in A, $Q^2C_N$ was smaller. Although all five
periods in A satisfied the linear stability conditions,
both rms emittances more than doubled and the transmission
was only $95.62\%$.

To identify the source of the longitudinal growth in B,
we integrated the on-axis equations for 65\,536 particles.
The resulting $g_z$ of $108.9\%$ agrees with the full GPT
result. Linearizing the energy gain in $\delta\phi$ about
the reference orbit reduced $g_z$ to $0.03\%$. Linearizing
only the velocity dependence of the phase slip gave
$111.6\%$. Thus the curvature of the rf voltage accounts
for most of the growth in B. The decrease in $\epsilon_z$
between periods 4 and 6 in Fig.~\ref{fig:daw:beam}(d) partly reflects
the loss of particles in the longitudinal tails.

In C we tested the effect of the difference resonance
discussed by Cheng \textit{et al.}~\cite{Cheng1993}.
In a separate 1024-particle GPT calculation, we rotated
the normalized transverse coordinates in both planes at
the end of each of the first five periods, keeping the
arrival time and energy fixed. Each rotation preserves
the transverse emittance. A $20^\circ$ rotation per period
reduced $g_\perp$ from $138.3\%$ to $24.8\%$, consistent
with a coherent buildup of the coupling over successive
periods.

\begin{table}[!htb]
\caption{\label{tab:daw:input}Response to the input longitudinal
emittance at fixed Twiss parameters. Transverse emittances are
in $\pi~{\rm mm\,mrad}$ and longitudinal emittances are in
$\pi~{\rm deg\,MeV}$.}
\centering
\setlength{\tabcolsep}{2.2pt}
\begin{ruledtabular}
\begin{tabular}{ccrrr}
Case & $\epsilon_z^{\rm in}$ & $\mathcal{T}$ (\%) & $\epsilon_{n,\perp}^{\rm out}$ & $\epsilon_z^{\rm out}$\\
\hline
A & 0.080 & 95.62 & 1.039 & 0.194\\
 & 0.120 & 88.97 & 1.149 & 0.338\\
 & 0.160 & 82.06 & 1.225 & 0.458\\
\hline
B & 0.080 & 95.11 & 0.388 & 0.167\\
 & 0.120 & 88.50 & 0.415 & 0.236\\
 & 0.160 & 81.84 & 0.432 & 0.281\\
\hline
C & 0.080 & 99.70 & 0.721 & 0.084\\
 & 0.120 & 98.60 & 0.868 & 0.126\\
 & 0.160 & 96.62 & 0.970 & 0.165\\
\hline
D & 0.080 & 99.13 & 0.330 & 0.091\\
 & 0.120 & 96.37 & 0.348 & 0.141\\
 & 0.160 & 92.34 & 0.367 & 0.187\\
\end{tabular}
\end{ruledtabular}
\end{table}

We varied the input longitudinal emittance at fixed Twiss
parameters by reweighting the GPT trajectories with the
ratio of the new and nominal Gaussian densities
(Table~\ref{tab:daw:input}). Doubling $\epsilon_z^{\rm in}$
to $0.160\pi~{\rm deg\,MeV}$ reduced the transmission
to $82.06\%$, $81.84\%$, $96.62\%$, and $92.34\%$
in A--D, respectively. The transverse emittance increased
most in C, from 0.72 to $0.97\pi~{\rm mm\,mrad}$.
In B, the output longitudinal emittance increased even
as its fractional growth decreased. Over the range
studied, a broader input longitudinal distribution thus
tended to increase the output emittances in both planes.
For case D, we also reweighted the trajectories to
increase the normalized input emittance in each transverse
plane from 0.30 to $0.45\pi~{\rm mm\,mrad}$ at fixed
Twiss parameters and nominal longitudinal emittance.
The transmission remained at $99.13\%$, and $g_\perp$
and $g_z$ changed by less than 0.3 percentage points
each. Increasing only the input longitudinal emittance
by $50\%$ reduced the transmission to $96.37\%$.

To test sensitivity to rf errors, we compared D with a
14-tank, 175-cell lattice optimized over 48 realizations
of static rf errors. We tracked 512 particles in GPT for
each of 224 new paired realizations without retuning.
Independent Gaussian amplitude and phase errors had rms
values of $0.1\%$ and $0.1^\circ$ per tank and $0.5\%$
and $0.5^\circ$ per cell. The phase cut followed the
perturbed reference particle. The alternative lattice
met the $99\%$ transmission target in 215 of 224 trials,
compared with 126 for D, at the cost of a larger mean
transverse emittance growth ($41.1\%$ versus $14.2\%$).

Case D is 10.16~m long, $37\%$ shorter than the 16.15-m
reference design~\cite{Takeuchi2023DAW}. For the reference
design, we assume that each bridge accounts for $4\%$
of the combined wall loss in the bridge and its two
adjacent tanks. Under this assumption, the total peak
rf wall loss is 4.95~MW, comparable to the 5.00~MW
estimated for D. {\revisioncolor For the continuous cavity in D,
the estimated field droop from the feed to the
opposite end is $0.24\%$.} We used a coupling coefficient of $0.50$
and a geometric mean of $1.0\times10^4$ for the unloaded
quality factors of the accelerating and coupling cells. This systematic drop is
smaller than the $0.5\%$ rms cell amplitude error
considered above.

Using the guidelines of Sec.~\ref{sec:apf:theory}, we
designed a quadrupole-free CCL for the intermediate-velocity
section of the muon linac. Case D maintained low emittance
growth even when both transverse input emittances were
increased by $50\%$. When rf errors were included in the
optimization, the resulting lattice met the transmission
target more consistently.

\begingroup
\section{CONCLUSIONS}
\label{sec:apf:summary}

We investigated the use of phase slip for alternating-phase
focusing in a coupled-cavity linac. We derived the range
of simultaneous longitudinal and transverse stability
by including the mean rf force, second-order focusing
from the alternating force, and finite-gap corrections.
With two tanks per period, the cell lengths can be chosen
so that the synchronous phase rises in the first tank and
falls in the second. This can increase the phase excursion and strengthen
second-order focusing at a given period length.

We applied this method to the disk-and-washer section
of the J-PARC muon linac. All four lattices satisfied
the local linear stability conditions. With equal phase
advances, the curvature of the rf voltage more than
doubled the longitudinal emittance. With a longitudinal
phase advance twice the transverse one, the transverse
emittance more than doubled, consistent with a
synchrobetatron resonance. Allowing the phase advance
ratio to vary from period to period in the two-tank
lattice reduced the mean emittance growth to $11.6\%$
at a transmission of $99.13\%$.

Increasing the transverse input emittances by $50\%$
left the transmission unchanged, whereas the same
fractional increase in longitudinal emittance reduced
it to $96.37\%$. Including rf errors in the optimization
increased the fraction of trials meeting the $99\%$
transmission target from $56\%$ to $96\%$ at the cost
of greater transverse emittance growth. These results
indicate that alternating-phase focusing can shorten
the DAW section by about 6~m at comparable peak rf power.
\par
\endgroup

\begingroup
\begin{acknowledgments}
The author thanks Nguyen Huynh Phuc for
his contributions to the preliminary investigations of
APF in the DAW-CCL~\cite{NguyenQualifying}.
This work was supported by JSPS KAKENHI Grant Numbers
JP25H01295 and JP25K24694 (formerly JP25H00401) and by the
JST FOREST Program under Grant No.~JPMJFR212O.
\end{acknowledgments}

\section*{Data Availability}

The data that support the findings of this article are
not publicly available. The data are available from the
author upon reasonable request.

\section*{AI Use Disclosure}

OpenAI ChatGPT and Codex were used to assist with the
development of simulation and analysis codes, figure
preparation, and manuscript preparation. They were also
used to check the theoretical calculations and to derive
and evaluate the second-order finite-gap corrections
$\Delta_x$ and $\Delta_z$ in Eq.~(\ref{eq:apf:discrete}).
The author directed their use, verified the numerical
results, figures, and scientific content, and takes full
responsibility for the manuscript.
\par
\endgroup

\appendix
\section{Cell-averaged equations of motion}
\label{app:apf:smooth}

We assume paraxial motion and neglect space charge and
external focusing. Linearizing Eq.~(\ref{eq:apf:ref})
at fixed $\beta_g$ gives
\begin{equation}
 \frac{d\delta\phi}{ds}=-\frac{k}{p^3}\delta\gamma,
 \qquad
 \frac{d\delta\gamma}{ds}
 =-\frac{eG}{mc^2}\sin\phi_s\,\delta\phi .
 \label{eq:apf:linphase}
\end{equation}
Holding $p$ fixed when eliminating $\delta\gamma$ yields
\begin{equation}
 \frac{d^2\delta\phi}{ds^2}
 =\frac{keG}{mc^2p^3}\sin\phi_s\,\delta\phi .
 \label{eq:apf:smoothz}
\end{equation}

For an axisymmetric rf field in vacuum, Maxwell's equations
give, to first order in radius $r$,
\begin{equation}
 E_r=-\frac{r}{2}\,\partial_s E_z,\qquad
 B_\theta=\frac{r}{2c^2}\,\partial_t E_z .
 \label{eq:apf:nearaxis}
\end{equation}
Here $E_z$ is the on-axis field. Along the reference orbit,
$d/ds=\partial_s+(\beta c)^{-1}\partial_t$ when acting on
the field. The Lorentz force then gives the equation for
the normalized transverse momentum $u_x=P_x/(mc)$,
\begin{equation}
 \frac{du_x}{ds}=-\frac{ex}{2\beta mc^2}
 \left(\frac{dE_z}{ds}
 -\frac{1}{\beta\gamma^2 c}\frac{\partial E_z}{\partial t}\right).
 \label{eq:apf:force}
\end{equation}

Consider a particle entering gap $i$ parallel to the axis
at offset $x_i$. To first order in the gap voltage, we
integrate Eq.~(\ref{eq:apf:force}) along the unperturbed
orbit. The total derivative integrates to zero between
field-free boundaries. For a symmetric gap with center phase
$\phi_i=\phi_s(s_i)$, the integrated field is
$G\ell_i\cos\phi_i$. A time shift $\delta t$ changes the
phase by $\omega\delta t$, where $\omega=kc$. Hence
\begin{align}
 \int_i\partial_t E_z\,ds
 &=\omega\frac{\partial}{\partial\phi_i}
       (G\ell_i\cos\phi_i)
 =-\omega G\ell_i\sin\phi_i ,
 \label{eq:apf:fieldint}\\
 \Delta u_{x,i}
 &=-\frac{keG\ell_i}{2mc^2p^2}\sin\phi_i\,x_i .
 \label{eq:apf:smoothkick}
\end{align}
Distributing this kick over the cell length $\ell_i$ and
using $dx/ds=u_x/p$ at fixed $p$ gives
\begin{equation}
 \frac{d^2x}{ds^2}=-\frac{keG}{2mc^2p^3}\sin\phi_s\,x .
 \label{eq:apf:smoothx}
\end{equation}
With $u=s/L$, the coefficients in
Eqs.~(\ref{eq:apf:smoothz}) and (\ref{eq:apf:smoothx})
acquire a factor of $L^2$. Substituting Eq.~(\ref{eq:apf:q})
then gives Eq.~(\ref{eq:apf:hill}).

\section{Averaging the periodic focusing force}
\label{app:apf:average}

Write Eq.~(\ref{eq:apf:hill}) as $y''+af(u)y=0$, with
$a=Q$ for $y=x$ and $a=-2Q$ for $y=\delta\phi$. We seek
a constant-coefficient equation $Y''+K Y=0$ for the slow
coordinate $Y$ ($X$ or $\Phi$). We separate the variation
within a period by writing
\begin{equation}
 y=\rho(u)Y+\sigma(u)Y',\qquad
 \langle \rho\rangle=1,\quad\langle \sigma\rangle=0 ,
 \label{eq:apf:slow}
\end{equation}
where $\rho$ and $\sigma$ are periodic and $\langle\cdot\rangle$
denotes the average over $0\le u\le1$. Substituting and
equating the coefficients of $Y$ and $Y'$ gives
\begin{align}
 \rho''+(af-K)\rho-2K\sigma'&=0,\nonumber\\
 \sigma''+(af-K)\sigma+2\rho'&=0 .
 \label{eq:apf:slowcoefs}
\end{align}
Averaging the first equation yields $K=a\langle f\rho\rangle$.
For small $a$ at fixed $f$, write $\rho=1+a\rho_1+O(a^2)$ and
$\sigma=O(a)$. Then $K=a\bar f+O(a^2)$ and
\begin{equation}
 \rho_1''=-(f-\bar f)=-F',\qquad \rho_1'=-F ,
\end{equation}
where periodicity fixes the integration constant. Since
$\langle \rho_1\rangle=0$, integration by parts gives
\begin{equation}
 \langle f\rho_1\rangle=\langle F'\rho_1\rangle
 =-\langle F\rho_1'\rangle=\langle F^2\rangle=C .
\end{equation}
Thus $K=a\bar f+a^2C+O(a^3)$. Setting $a=Q$ and $-2Q$
gives the averaged equations~(\ref{eq:apf:smooth}).

For use with discrete gaps, the Fourier coefficients
$f_r=\int_0^1 f(u)e^{-2\pi i r u}\,du$ give
$F_r=f_r/(2\pi i r)$ for $r\ne0$ and $F_0=0$. Parseval's
identity then yields
\begin{equation}
 C=\sum_{r\ne0}\frac{|f_r|^2}{(2\pi r)^2}.
 \label{eq:apf:fourier2}
\end{equation}

For the symmetric parabolic profile in
Eq.~(\ref{eq:apf:parabola}), set $v=u$ and take
$|P|,A\ll1$. To leading order,
\begin{align}
 \bar f&\simeq P-A/3,\\
 F(u)&\simeq-\frac{2A}{3}u(1-u)(1-2u),\\
 C&\simeq\frac{4A^2}{9}
 \int_0^1 u^2(1-u)^2(1-2u)^2\,du
 =\frac{2A^2}{945}.
 \label{eq:apf:parabolicC}
\end{align}
Near cancellation of the first-order term, let
$\delta=P-A/3=O(A^3)$. Expanding the sine one order
beyond the linear approximation gives
\begin{equation}
 \bar f=\delta+\frac{8A^3}{2835}+O(A^5)
 \label{eq:apf:cubic}
\end{equation}
for this prescribed parabola.

For one symmetric tank per APF period, we set
$L=n\beta_g\lambda/2$ and $p=\beta_g\gamma_g$.
In the small-phase limit, Eqs.~(\ref{eq:apf:A}) and
(\ref{eq:apf:q}) then give $Q\simeq4A$. In the smooth
model with negligible finite-gap corrections,
Eq.~(\ref{eq:apf:window}) reduces to $-QC<\bar f<2QC$.
Using Eq.~(\ref{eq:apf:parabolicC}), we obtain the width
of this interval at a given $A$,
\begin{equation}
 \delta\bar f\simeq 3QC\simeq\frac{24A^3}{945}\propto n^6 .
 \label{eq:apf:scaling}
\end{equation}
The scaling follows from $A\propto n^2$ for a given
particle species at fixed $\beta_g$, $G$, and $\lambda$.
The cubic shift in Eq.~(\ref{eq:apf:cubic}) is of the same
order as this width. Thus linearizing $\sin\phi_s$ can
shift the predicted boundaries in $P$ even when the width
is well approximated.

Equation~(\ref{eq:apf:scaling}) describes the range of
reference phase profiles that allow simultaneous stability.
The longitudinal acceptance of a bunch is a separate
quantity. For a period spanning several tanks, $C_N$ depends
on the relative positions of the focusing and defocusing
gaps, so the total cell count alone does not determine
the width.

\section{Linear transport through a finite rf gap}
\label{app:apf:gap}

\subsection{Near-axis equations}

Let $s$ denote distance along the axis, with the center
of a gap at $s=0$. Write the on-axis field as
$E_z(0,s,t)=\widehat E(s)\cos\psi$, where
$\psi=\omega t+\psi_{\rm rf}$ includes the gap polarity and
$\omega=kc$. Define
\begin{equation}
 h=\frac{e\widehat E}{mc^2},\quad H=h\cos\psi,\quad
 S=h\sin\psi .
\end{equation}
In this appendix a prime denotes a total derivative with
respect to $s$ along the reference trajectory. The reference
equations are $\gamma'=H$ and $\psi'=k\gamma/p$.
For longitudinal deviations $z=\delta\psi$ and
$w=-\delta\gamma$, linearization gives
\begin{equation}
 \binom{z}{w}'=
 \begin{pmatrix}0&k/p^3\\ S&0\end{pmatrix}\binom{z}{w}.
 \label{eq:apf:long}
\end{equation}

Substituting the near-axis fields of Eq.~(\ref{eq:apf:nearaxis})
into the Lorentz force and using
$H'=h'\cos\psi-k\gamma S/p$ gives
\begin{equation}
 x'=\frac{u_x}{p},\qquad
 u_x'=-\frac{x}{2}
 \left(\frac{\gamma}{p} H'+\frac{k S}{p^2}\right).
 \label{eq:apf:raw}
\end{equation}
The auxiliary variable $v_x=u_x+\gamma Hx/(2p)$ removes
the derivative of the field. Using $p'=\gamma H/p$ yields
\begin{align}
 \binom{x}{v_x}'&=
 \begin{pmatrix}-a&1/p\\-b&a\end{pmatrix}\binom{x}{v_x},
 \label{eq:apf:trans}\\
 a&=\frac{\gamma H}{2p^2},\qquad
 b=\frac{k S}{2p^2}+\frac{\gamma^2+2}{4p^3}H^2 .
 \label{eq:apf:ab}
\end{align}
At field-free boundaries $v_x=u_x$. Both coefficient
matrices are traceless, so each fundamental matrix has unit
determinant. The explicit $H^2$ term is only one part of
the second-order correction. Changes in the reference
trajectory and in the displacement also contribute.

\subsection{Expansion of the equivalent gap map}

Introduce the drift matrix
$\mathsf D(d)=\left(\begin{smallmatrix}1&d\\0&1\end{smallmatrix}\right)$.
For a cell of length $\ell_i$ centered on its gap, define
the half-cell drift coefficients at the entrance ($-$) and
exit ($+$) by
\begin{equation}
 d_{x,i}^{\pm}=\frac{\ell_i}{2p_{i,\pm}},\qquad
 d_{z,i}^{\pm}=\frac{k\ell_i}{2p_{i,\pm}^{\,3}} .
 \label{eq:apf:drifts}
\end{equation}
We suppress the plane index where no ambiguity arises.
Let $D=\sum_i(d_i^-+d_i^+)$ be the sum over one period
at the nominal settings and $\mathsf N=\operatorname{diag}(1,D)$.
In the coordinates scaled by $\mathsf N$, the drift
coefficients sum to unity.

For each gap, replace $h$ by $\eta h$ while holding its
entrance energy and entrance phase fixed. Let
$\mathsf M_i(\eta)$ be the resulting cell matrix, including
the change of the reference trajectory inside the cell.
Removing the half-cell drifts defines the gap map
\begin{align}
 \mathsf G_i(\eta)&=\mathsf N
 \mathsf D[-d_i^+(\eta)]\,\mathsf M_i(\eta)
 \mathsf D(-d_i^-)\mathsf N^{-1}
 \nonumber\\
 &=\mathsf I+\eta\mathsf J_i+\eta^2\mathsf K_i+O(\eta^3),
 \label{eq:apf:strip}\\
 \mathsf J_i&=\begin{pmatrix}a_i&b_i\\-c_i&-a_i\end{pmatrix},
 \qquad (\mathsf K_i)_{21}=-c_{2i} .
 \label{eq:apf:J}
\end{align}
The exit drift removed in Eq.~(\ref{eq:apf:strip}) uses the
exit momentum at the trial strength $\eta$. The normalization
$D$ is fixed. Here $a_i,b_i$ are gap coefficients, whereas
$a,b$ in Eq.~(\ref{eq:apf:ab}) are local functions.

For a symmetric gap define the effective voltage in units of
$mc^2/e$ and the phase extrapolated to its center by
\begin{align}
 U_i&=\int_{-\ell_i/2}^{\ell_i/2}h_i(s)
       \cos\!\left(\frac{k s}{\beta_{i,-}}\right)ds,\\
 \varphi_i&=\psi_{i,-}+\frac{k\ell_i}{2\beta_{i,-}} .
 \label{eq:apf:extrapolated}
\end{align}
To first order the particle travels at its entrance speed.
The integral of the odd part of the field factor vanishes,
and Eqs.~(\ref{eq:apf:long}) and~(\ref{eq:apf:trans}) give
\begin{align}
 c_{x,i}&=\frac{D_x k U_i}{2p_{i,-}^2}\sin\varphi_i,
 &
 c_{z,i}&=-D_z U_i\sin\varphi_i .
 \label{eq:apf:kick}
\end{align}
The difference between $\varphi_i$ and the actual phase at
the center first affects the kick at second order.

For an arbitrary field profile, expand
$\gamma=\sum_{m\geq0}\eta^m\gamma_m$ and similarly for
$\psi$. With $p_0=(\gamma_0^2-1)^{1/2}$, the first two
corrections follow from
\begin{align}
 \gamma_1'&=h\cos\psi_0,\quad
 &\psi_1'&=-k\gamma_1/p_0^3,\\
 \gamma_2'&=-h\psi_1\sin\psi_0,\quad
 &\psi_2'&=-\frac{k\gamma_2}{p_0^3}
 +\frac{3k\gamma_0\gamma_1^2}{2p_0^5}.
\end{align}
Here $\psi_0(s)$ denotes the zero-field phase along the cell,
and all corrections vanish at the entrance. Expand the
coefficient matrix of Eq.~(\ref{eq:apf:long}) or
(\ref{eq:apf:trans}) as $\sum_m\eta^m\mathsf L_m$ along
this trajectory. The corresponding fundamental matrix
coefficients obey
\begin{equation}
 \mathsf M_m'=\sum_{l=0}^{m}\mathsf L_l\mathsf M_{m-l},
 \qquad m=0,1,2 ,
 \label{eq:apf:rec}
\end{equation}
with $\mathsf M_0=\mathsf I$ and $\mathsf M_1=\mathsf M_2=0$
at the entrance. Substituting their exit values and the
expanded exit drift into Eq.~(\ref{eq:apf:strip}) gives
$\mathsf J_i$ and $\mathsf K_i$.

\section{Effective focusing in a sequence of accelerating gaps}
\label{app:apf:product}

\subsection{Expansion of the period matrix}

For each plane define the normalized drift coordinate of
gap $i$ and the separation of two gaps by
\begin{equation}
 t_i=\frac{\sum_{l<i}(d_l^-+d_l^+)+d_i^-}{D},
 \quad r_{ij}=t_j-t_i\;(i<j).
 \label{eq:apf:positions}
\end{equation}
Any field-free space between cells is included in the
corresponding drift sums. The normalized cell matrix is
\begin{equation}
 \mathsf R_i(\eta)=\mathsf D(d_i^+/D)
 \mathsf G_i(\eta)\mathsf D(d_i^-/D).
 \label{eq:apf:normalizedcell}
\end{equation}
The external drifts and the entrance states of all cells are
those of the nominal trajectory. Thus $\eta$ orders the
local gap contributions. Varying it in this product does
not represent a scan of the rf power of the entire linac.

Let $\mathsf R=\mathsf R_N\cdots\mathsf R_1$ for $N$ gaps
and write $\operatorname{Tr}\mathsf R=2+\eta\tau_1+
\eta^2\tau_2+\cdots$. Cyclic invariance of the trace gives
$\tau_1=-\sum_i c_i$. At second order there are contributions
from a single $\mathsf K_i$ and from each pair of
$\mathsf J_i$ and $\mathsf J_j$. The unit determinant of
$\mathsf G_i$ implies $\operatorname{Tr}\mathsf K_i=a_i^2-b_i c_i$,
so that
\begin{equation}
 \operatorname{Tr}[\mathsf D(1)\mathsf K_i]
 =a_i^2-b_i c_i-c_{2i}.
\end{equation}
For the pair $i<j$, writing $r=r_{ij}$ yields
\begin{align}
 &\operatorname{Tr}[\mathsf D(1-r)\mathsf J_j
                      \mathsf D(r)\mathsf J_i]\nonumber\\
 &\quad=2a_i a_j-b_j c_i-b_i c_j
 +(1-2r)(c_i a_j-a_i c_j)\nonumber\\
 &\qquad{}+r(1-r)c_i c_j .
 \label{eq:apf:pair}
\end{align}
We determine the effective coefficient $K$ by matching the
trace of the one-period map to that of $Y''+KY=0$ over
$\Delta u=1$. The latter is $2-K+K^2/12+O(K^3)$.
Thus $K=-\eta\tau_1+\eta^2(\tau_1^2/12-\tau_2)+O(\eta^3)$.
Collecting terms gives
\begin{align}
 K&=\eta\mathcal A+
     \eta^2(\mathcal B+\Delta)+O(\eta^3),
 \label{eq:apf:sum}\\
 \mathcal A&=\sum_i c_i,\qquad
 \mathcal B=\frac{\mathcal A^2}{12}
   -\sum_{i<j}r_{ij}(1-r_{ij})c_i c_j ,
 \label{eq:apf:ag}\\
 \Delta&=\sum_i c_{2i}-\left(\sum_i a_i\right)^2
               +\mathcal A\sum_i b_i \nonumber\\
 &\quad-\sum_{i<j}(1-2r_{ij})(c_i a_j-a_i c_j).
 \label{eq:apf:delta}
\end{align}
The first-order term $\mathcal A$ and the alternating term
$\mathcal B$ are present for thin kicks. The last sum in
Eq.~(\ref{eq:apf:delta}) vanishes if reflection about the
midpoint preserves $a_i$ and $c_i$ and maps $t_i$ to
$1-t_i$. We retain this sum for an accelerating sequence.

\subsection{Frozen and accelerating periods}

In the frozen approximation, we use a common reference
momentum $p$ for all external drifts in
Eq.~(\ref{eq:apf:normalizedcell}). The expansion of the gap
map in Eq.~(\ref{eq:apf:strip}) retains the momentum variation within each gap.
In particular, the exit drift removed from $\mathsf M_i(\eta)$
uses the exit momentum at the trial strength $\eta$.

For the external drifts, $D_x=L/p$, $D_z=kL/p^3$,
and $t_i=s_i/L$ in both planes. Let
$w_i=U_i/\sum_l U_l$, $f_i=\sin\varphi_i$, and
$Q=kL\sum_i U_i/(2p^3)$. Then $c_{x,i}=Qw_i f_i$ and
$c_{z,i}=-2Qw_i f_i$. Substitution in
Eq.~(\ref{eq:apf:ag}) gives
\begin{align}
 \bar f&=\sum_i w_i f_i,\nonumber\\
 C_N&=\frac{\bar f^2}{12}-
 \sum_{i<j}r_{ij}(1-r_{ij})w_iw_j f_i f_j .
 \label{eq:apf:cn}
\end{align}
Equivalently, $C_N$ is the integral of the square of the
zero-mean periodic primitive of
$\sum_i w_i f_i\delta(u-t_i)-\bar f$. This follows by
inserting the Fourier coefficients of the discrete profile
into Eq.~(\ref{eq:apf:fourier2}) and using
\begin{equation}
 \sum_{l\ne0}\frac{e^{2\pi i l r}}{(2\pi l)^2}
 =\frac{1}{12}-\frac{r(1-r)}{2},
 \quad 0\leq r\leq1 .
\end{equation}
Thus $C_N\geq0$, and Eq.~(\ref{eq:apf:sum}) at $\eta=1$
gives $K_x$ and $K_z$ in Eq.~(\ref{eq:apf:discrete}).

During acceleration the two drift coordinates differ.
Equations~(\ref{eq:apf:sum})--(\ref{eq:apf:delta})
then apply separately to each plane, using the actual
entrance and exit momenta. The ratios $-2$ and $4$
between the corresponding terms are no longer exact.

The period expansion can also be avoided by multiplying
the individual maps before taking the trace. If only
second-order gap coefficients are available, one may use
the first three entries $G_{11}$, $G_{12}$, and $G_{21}$ of
$\mathsf I+\mathsf J_i+\mathsf K_i$ and set
\begin{equation}
 G_{22}=(1+G_{12}G_{21})/G_{11}
\end{equation}
for $G_{11}\ne0$. This preserves the determinant and
changes the single-gap expansion only at third and higher
orders. The ordered product then retains higher-order
products of kicks at different gaps.

\subsection{Phase advance of the injected beam}

In fixed coordinates let $\mathsf M(s)$
transport deviations from the linac entrance to $s$, and
let the entrance covariance be
$\bm\Sigma_0=\mathsf B_0\mathsf B_0^{\mathsf T}$,
where $\mathsf B_0$ is lower triangular with positive
diagonal entries. Writing $\mathsf Y(s)=\mathsf M(s)\mathsf B_0$,
we obtain
\begin{align}
 \chi(s)&=\arg\!\left[Y_{11}(s)+iY_{12}(s)\right],\\
 \Delta\mu_{\rm Tw}&=\chi(s_b)-\chi(s_a).
 \label{eq:apf:twiss}
\end{align}
We unwrap $\chi$ along the lattice. Equation~(\ref{eq:apf:trace}) uses
$R=\mathsf M(s_b)\mathsf M(s_a)^{-1}$. For an ellipse
matched to this periodic map, the two definitions give the
same phase advance on the same branch. For the ellipse
transported from the entrance of an accelerating linac,
the two values generally differ.

% REVTeX selects apsrev4-2 and supplies the PRAB bibliography settings.
\bibliography{references}
\end{document}